\def\RELEASE{1}  %
\def\ANON{0}     %
\def\SQUEEZE{0}  %

\documentclass[letterpaper,twocolumn,10pt]{article}
\PassOptionsToPackage{hyphens}{url}\usepackage{hyperref}
\usepackage{usenix-2020-09}

\usepackage[noend]{algpseudocode}
\usepackage{algorithmicx}
\usepackage{booktabs}
\usepackage{caption}
\usepackage{comment}
\usepackage[inline]{enumitem}
\usepackage[olditem,oldenum]{paralist}
\usepackage{graphicx}
\usepackage{listings}
\usepackage{multirow}
\usepackage{xcolor}
\usepackage{xspace}
\usepackage{libertine}
\usepackage{microtype}
\usepackage{tikz}
\usepackage{gnuplot-lua-tikz}
\usepackage{tabularx}
\usepackage{subcaption}
\usepackage{algorithm} %

\usepackage{makecell} %

\usetikzlibrary{arrows.meta, positioning, calc, shapes.geometric, tikzmark}

\microtypecontext{spacing=nonfrench}

\hypersetup{
  pdflang={en},
  pdfdisplaydoctitle}

\definecolor[named]{OurPurple}{cmyk}{0.55,1,0,0.15}
\definecolor[named]{OurDarkBlue}{cmyk}{1,0.58,0,0.21}
\hypersetup{
  colorlinks,
  linkcolor=OurPurple,
  citecolor=OurPurple,
  urlcolor=OurDarkBlue,
  filecolor=OurDarkBlue}

\if \SQUEEZE 1
\setlist[itemize]{
  leftmargin=*,
  itemsep=2pt,
  topsep=2pt}

\fi

\def\Snospace~{\S{}}

\newcommand{\evalgraphscale}{0.38}
\newcommand{\evalsubfigscale}{0.38}

\newcommand{\fakepara}[1]{\vspace{0mm}\noindent\textbf{#1}}

\newcommand{\codefrag}[1]{{\ttfamily\footnotesize #1}}

\if \RELEASE 1
  \def\NOTES{0}
\else
  \def\NOTES{1}
\fi
\if \NOTES 1
  \newcommand{\XXX}[1]{{\color{red}{XXX {#1}}}}
  \newcommand{\antoine}[1]{{\color{teal}{[\textbf{AK:} {#1}]}}}
  \newcommand{\va}[1]{{\color{violet}{[\textbf{VA:} {#1}]}}}
  \newcommand{\ms}[1]{{\color{olive}{[\textbf{MS:} {#1}]}}}
  \newcommand{\ali}[1]{{\color{brown}{[\textbf{AL:} {#1}]}}}
  \newcommand{\todo}[1]{{\color{blue}{TODO: {#1}}}}
\else
  \newcommand{\XXX}[1]{}
  \newcommand{\antoine}[1]{}
  \newcommand{\va}[1]{}
  \newcommand{\ms}[1]{}
  \newcommand{\ali}[1]{}
  \newcommand{\todo}[1]{}
\fi

\newcommand{\ie}{i.e.\xspace}

\if \ANON 1
  \newcommand{\sys}{ShortKut\xspace}
\else
  \newcommand{\sys}{Palette\xspace}
\fi

\definecolor{modifierblue}{RGB}{0,70,140}
\newcommand{\primitive}[1]{\textcolor{modifierblue}{{\texttt{#1}}}}
\newcommand{\parts}{\mathcal{P}}
\newcommand{\vertices}{\mathcal{V}}

\begin{document}
\date{}
\title{Generating Representative Microservice Benchmarks with \sys}

\if \ANON 1
  \author{Anonymous Submission \#1598 (\pageref{page:last} pages)}
\else
  \author{
    Ali Fahad Khan Lodhi\\
    Max Planck Institute for Software Systems
    \and
    Vaastav Anand\\
    ETH Z\"urich
    \and
    Matheus Stolet\\
    Max Planck Institute for Software Systems
    \and
    Jonathan Mace\\
    Microsoft Research
    \and
    Antoine Kaufmann\\
    Max Planck Institute for Software Systems
    }
\fi

\maketitle

\begin{abstract}
Researchers need production-scale microservice systems to evaluate new
techniques. However, access to production deployments is limited. Consequently, they either use
open-source or handcrafted benchmarks, which are often too small and simple to stand in for
those deployments. To make these benchmarks more realistic, researchers leverage
workload information from production traces. However, this
does not yield reusable benchmark systems, because different experiments 
have different requirements: traces inevitably lack information such as
what services compute, or span thousands of services that
do not fit in research testbeds.

We present \sys, a framework that turns distributed traces into runnable
microservice systems retaining the properties an experiment needs.
\sys infers a \emph{system topology} from traces that captures service
dependencies, request execution paths, and latency propagation. Researchers
apply \emph{realization choices} to the topology, such as downscaling or
choosing whether services sleep or compute. \sys compiles the result
into an application and steers it toward the learned behavior.
In our evaluation, we show that \sys clones match the original applications' latency
behavior, even under injected latency. Moreover, we show that \sys can turn Uber's
production traces into a runnable system that downscales to 14 containers.
\end{abstract}

\providecommand{\pending}[1]{\textcolor{red}{[#1]}}

\section{Introduction}

Researchers propose new techniques for microservice systems:
distributed tracing infrastructure~\cite{zhang2023benefit},
latency and what-if analysis~\cite{zhang2023latenseer},
resource management and SLO enforcement~\cite{deshpande2026agar},
and communication stacks.
Validating such a technique requires an \emph{intervention} experiment:
introducing the technique into a microservice system and observing its
response.
For the result to carry over to production, the system must be
\emph{representative} for that experiment: it must exhibit the behavior the
technique is sensitive to, such as production-scale call graphs for a tracing framework,
realistic latency propagation for a what-if analysis, or
realistic resource contention for a scheduler.

Access to production-scale systems is restricted.
Even those with access are limited in the scope of their experiments
to avoid disrupting operation.
Most work therefore evaluates on open-source benchmarks,
such as DeathStarBench~\cite{gan2019open} and TrainTicket~\cite{zhou2018poster}.
These benchmarks are not representative for most such
experiments~\cite{seshagiri2022sok}:
the largest has 45 services, while Uber, Meta, and Alibaba report thousands~\cite{lee2024tale,huye2023lifting,luo2021characterizing}.

To make benchmarks more realistic, researchers extract workload
information, such as request arrival rates or per-endpoint request mixes, from
production traces~\cite{zhang2022crisp,luo2021characterizing,google2019clusterdata}, and use them
on existing benchmarks~\cite{wang2024autothrottle}.
While, the workload comes from production, the system itself remains the benchmark.
Conversely, synthetic generators~\cite{detti2023mubench,satish2025mewbie,microbricks}
produce bespoke systems that are tailored to narrow use-cases.
For example, MicroBricks~\cite{microbricks}, built to evaluate a tracer,
preserves the structural characteristics of the executions. However, it executes all
downstream calls concurrently, making its clone systematically faster than the original (\S\ref{sec:bg}) and
unsutiable for latency studies.
Thus, researchers are left with systems that are either too small, built for someone
else's experiment, or built by hand for their own.

The key challenge is that different experiments need different things from
the same traces. However, trace contents and experiment requirements
often differ in two major ways.
Traces inevitably lack information that every experiment needs: they do not
contain the code the services ran, so any system built from them must choose
what each service does depending on the experiment.
For example, a latency study can let a service sleep for its observed duration; 
a CPU scheduling study needs the service to consume CPU, and published traces do not
typically record CPU usage.
Traces also record more than any one experiment needs: reproducing
thousands of services is infeasible on a research testbed, and rarely
necessary: a latency study of one API can merge services it
does not depend on.
Thus, the same traces can lead to different representative systems
depending on what each experiment needs to preserve, add, change, or discard.

This paper presents \sys, a system to turn traces from a real
large-scale production system into a runnable system that retains the
properties a given experiment actually depends on, by composing a small set of
\emph{realization choices}.
The researcher explicitly chooses what properties need to be preserved
from the traces and the specific realization choices for generating a representative system
for their experiments.
\sys works in three steps.
First, \sys infers a \emph{system topology} from the traces: a service
dependency graph, Probabilistic Finite Automata (PFA) capturing request execution
paths, and Graphical Causal Models (GCM)~\cite{elwert2013graphical} capturing how latency propagates.
Inference is necessary because traces record observations, not the behavior
behind them: sibling-call ordering, alternative-path probabilities, and latency
propagation appear only indirectly, across many noisy requests.
Second, \sys applies the researcher's realization choices, which are either
structural, such as merging or downscaling, or per-service, such as whether
a service sleeps or consumes real CPU and memory.
\sys compiles the result into a complete microservice application using
Blueprint~\cite{anand2023blueprint}.
Third, a topology-preserving runtime steers the running application toward
the learned behavior, as the generated system runs on different hardware
than the original.
To ensure this steering does not mask the intervention under study, \sys can
calibrate once and freeze before an intervention experiment.

We evaluate \sys on a configurable microbenchmark, DeathStarBench's Hotel
Reservation, TrainTicket, and Uber's production
traces~\cite{zhang2022crisp}.
From the Uber traces, \sys generates a runnable system of
1013 services, far beyond the 45 of the largest open-source benchmark.
\sys can also downscale the system to 14 containers, keeping a target API's
latency close to the full-size system's and preserving the structural
properties of requests.
\sys-clones match original latency distributions,
and latency perturbations propagate through our clones 
as they do through the original systems.
We show that different realization choices produce different resource footprints: 
sleep-based and compute-based services achieve comparable latencies but differ in CPU utilization by 2.2$\times$.
\sys generates a system in minutes for most systems and about an hour for Uber when all modeling
features are enabled.

This paper contributes:
\begin{compactitem}
  \item A framework that composes realization choices over a topology
        inferred from traces to build a representative system for each
        experiment.
  \item Topology reconstruction from noisy traces: PFAs for call ordering,
        concurrency, and probabilistic paths, and per-API causal latency models
        with request-level state.
  \item Runtime steering of generated services toward the learned behavior on
        new hardware, with a calibrate-then-freeze mode that keeps
        interventions visible.
\end{compactitem}
\section{Background and Motivation}%
\label{sec:bg}

\subsection{Need for Representative Benchmarks}

The heterogeneity of microservice systems creates a vast design space and, consequently, a wide range of possible interventions.
Interventions vary by use-case.
For example, researchers developing a new tracing framework, such as Hindsight~\cite{zhang2023benefit},
care about preserving the structural properties of the system such as the fan-out width and the call stack depth.
In contrast, researchers developing data integrity mechanisms, such as Aletheia~\cite{ferreira2026aletheia},
care about preserving execution semantics with data stores. 
Similarly, researchers conducting what-if analyses need to preserve relevant performance characteristics of the system, 
such as end-to-end latency in LatenSeer~\cite{zhang2023latenseer}, throughput in Slowpoke~\cite{xie2026slowpoke}, or SLO compliance in Agar~\cite{deshpande2026agar}.

\fakepara{Limitations of Open Source Microservice Benchmarks.}
Open-source microservice benchmarks are popular evaluation testbeds for different researchers.
While these systems~\cite{gan2019open,zhou2018poster} are good development targets, they are not representative
production systems~\cite{seshagiri2022sok}.
This is problematic when the use-case requires properties these benchmarks do not exhibit. 
For example, experiments that test the scalability of distributed tracing
require the system to preserve production-scale structural properties, such as high service counts,
fan-ins, and fan-outs.
However, this is not possible with existing open source systems as
the largest available open source microservice system, TrainTicket~\cite{zhou2018poster}, has only 45 services
excluding caches and databases. In contrast, companies such as Uber, Meta, and Alibaba report more
than thousands of unique services in their deployment.

\begin{figure}
\centering
\includegraphics[scale=\evalgraphscale]{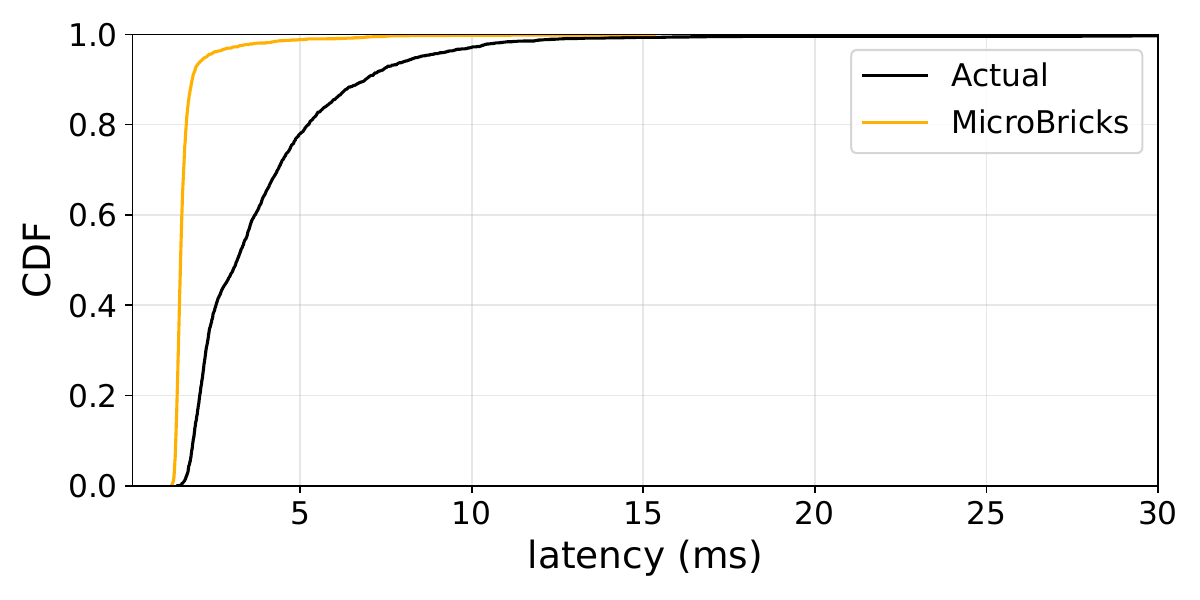}
\caption{End-to-End latency comparison of the original system and MicroBricks generated system for of the search API from the HotelReservation microservice system}
\label{fig:hotel_parallel}
\end{figure}

\fakepara{Limitations of Systems Generators.}
Microservice generators, such as $\mu$Bench~\cite{detti2023mubench} and the bespoke generators developed for Aletheia~\cite{aletheiaappgen} and Hindsight~\cite{zhang2023benefit}, can generate systems with diverse structural and performance characteristics.
However, these generators are typically designed for specific use cases, limiting the range of experiments they can support.
For example, consider the MicroBricks~\cite{microbricks} configurable application from Hindsight~\cite{zhang2023benefit}.
The MicroBricks application generator supports the generation of applications of different sizes and communication
patterns, preserving structural characteristics such as service fan-in and fan-out.
However, MicroBricks executes all downstream service calls concurrently, regardless of their ordering in the original system. 
While, this simplification is sufficient for Hindsight's use-case, it changes the end-to-end latency distribution, 
making the generated system unsuitable for latency-focused what-if analyses.
\autoref{fig:hotel_parallel} shows how this approach fails to preserve the end-to-end latency for
the HotelReservation system from the DeathStarBench microservice benchmark.

\begin{figure*}[t]%
\centering%
\includegraphics[width=0.95\linewidth]{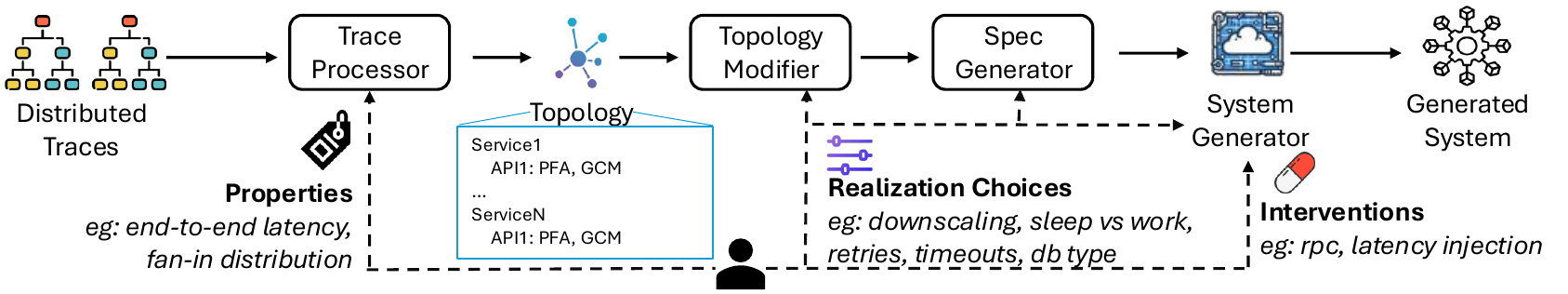}
\caption{\sys pipeline: inferring system topology from distributed traces, incorporating user-defined custom realizations and interventions to generate runnable systems with specified properties preserved.}%
\label{fig:design}%
\end{figure*}

\subsection{A Primer on Distributed Traces}

Developers and operators use distributed tracing~\cite{barham2004using,sigelman2010dapper} as
a critical monitoring and troubleshooting tool.
Distributed tracing frameworks
capture concrete execution behavior at individual request granularity,
as the request propagates across the various components of the system.

\fakepara{Contents of a Trace.} Each trace contains structural, temporal, and semantic data about the request execution.
Structurally, a trace is typically represented as a Directed Acyclic Graph (DAG) of spans, where
each span represents a unit of work done by a component in the system.
Edges between spans represent happened-before relationships~\cite{lamport2019time}
and represent communication between two components.
Developers control the granularity at which the tracing framework creates spans.
For a microservice system, the typical practice is to generate a span
that corresponds to each invocation of a service API involved in the execution of the request.
Optionally, developers can create further spans that have more fine-grained granularity.
Temporally, each span records its start time and duration.
Semantically, spans may contain additional events, such as unstructured log messages,
as well as tags and key-value annotations, such as error type and error code,
which encode execution details.

\fakepara{Open-Source Trace Datasets.} Cloud companies, such as Alibaba or Uber, often release
datasets of traces captured from production systems as part of
artifacts accompanying their research publications~\cite{luo2021characterizing,zhang2022crisp,lee2024tale}. Typically, these datasets
contain sanitized traces, \ie, traces with service and operation names anonymized,
randomized trace start times, and removed semantic information. Despite sanitization, traces still contain the
structural and temporal fields that represent the execution structure without exposing the semantics of the business
logic that produced these behaviors.
Furthermore, these datasets can contain millions of traces, 
each comprising hundreds or even thousands of spans, providing a rich source of observations of production system behavior.
\section{\sys Design}%
\label{sec:design}

\autoref{fig:design} shows the design pipeline of \sys.
\sys processes trace datasets to generate a system topology that encodes structural relationships, 
execution patterns, and performance characteristics of the observed
system. \sys converts this topology into specifications that preserve the learned characteristics
and uses Blueprint~\cite{anand2023blueprint}
to generate a full implementation of the system from these specifications.

The generated system is augmented with a topology-preserving runtime
that steers execution to reflect the original system's operation. 
\sys supports interventions by allowing users
to tailor the generated system
to their experimental needs, while preserving their desired properties.

\subsection{System Topology}

\sys generates a system topology from the statistics collected during trace processing;
the topology encodes the calculated statistical information into an abstract representation
which can be exposed to the user for further modification. The representation models the structural
relationships within the system through a directed graph that encodes the caller-callee interactions
between services and APIs, while a Probabilistic Finite Automaton (PFA) captures
the diverse execution pathways of each API. The topology models the performance properties
of the system by using a graphical causal model (GCM).
\sys users specify the properties to be preserved in the generated topology.

\fakepara{Directed Graph Represents Topology.} The system topology is a directed graph, $G=(P,V,E)$, 
where $P$ is the set of all 
services in the system, $V$ is the set of all APIs in the system, and $E$ is the set of all edges between all APIs.
Each partition in the graph, $p \in P$, encodes a single service. 
Each vertex in the graph, $v \in V$,
encodes a single unique API in the system and uniquely belongs to a single partition. 
Each vertex is uniquely identified by a combination
of its name and the partition it belongs to.
Each edge in the graph, $e \in E$, encodes a caller-callee relationship between any two APIs in the system.
Edges between vertices in the same partition encode local function calls while edges between vertices in
different partitions encode remote procedure calls.

\begin{figure*}[t]
\newcommand{\examplegraphheight}{0.29\columnwidth}
\centering
\begin{minipage}[t]{\columnwidth}
\vspace{0pt}
\captionsetup{type=figure}
\centering
        \resizebox*{!}{\examplegraphheight}{%
        \begin{tikzpicture}[
            >=Stealth,
            x=1.35cm,
            font=\small,
            state/.style={
                draw,
                rounded corners=2pt,
                minimum height=0.4cm,
                inner xsep=3pt,
                inner ysep=1pt,
                align=center
            },
            terminal/.style={
                state,
                rounded corners=6pt
            },
            edge/.style={
                ->,
                thin,
                >=Stealth
            },
            prob/.style={
                fill=white,
                inner sep=1pt
            }
        ]

        \node[terminal] (start) at (0,0) {start};

        \node[state] (op155) at (2,1.3)
            {C: $Op155$};

        \node[state] (second) at (4,1.3)
            {D: $Op155$ (2nd)};

        \node[state] (parallel) at (3,0)
            {A: $Op155 \parallel Op155$};

        \node[state] (op69) at (3,-1)
            {B: $Op69$};

        \node[terminal] (finish) at (6,0)
            {finish};

        \draw[edge]
            (start.north east)
            -- node[prob,above] {0.49}
            (op155.west);

        \draw[edge]
            (start.east)
            -- node[prob,above] {0.004}
            (parallel.west);

        \draw[edge]
            (start.south east)
            -- node[prob,below] {0.36}
            (op69.west);

        \draw[edge]
            (start.south)
            to[out=-75,in=-105,looseness=0.59]
            node[prob,below] {0.1496}
            (finish.south);

        \draw[edge]
            (op155.east)
            -- node[prob,above=5pt] {0.95}
            (second.west);

        \draw[edge]
            (second.east)
            -- node[prob,above] {1.0}
            (finish.north);

        \draw[edge]
            (op155.south)
            -- node[prob,below] {0.05}
            (finish.north west);

        \draw[edge]
            (parallel.east)
            -- node[prob,above] {1.0}
            (finish.west);

        \draw[edge]
            (op69.east)
            to[out=0,in=-135]
            node[prob,below] {1.0}
            (finish.south west);

        \end{tikzpicture}
        }
    \caption{Example PFA learned by \sys for Uber's service 50 op 144 from the CRISP trace dataset~\cite{zhang2022crisp}.}%
    \label{fig:example_pfa}%
\end{minipage}\hfill
\begin{minipage}[t]{\columnwidth}
\vspace{0pt}
\captionsetup{type=figure}
\centering
\resizebox*{!}{\examplegraphheight}{%
\begin{tikzpicture}[
    >=Stealth,
    x=0.975cm,
    font=\small,
    state/.style={
        draw,
        rounded corners=2pt,
        minimum height=0.45cm,
        inner xsep=4pt,
        inner ysep=2pt,
        align=center
    },
    edge/.style={
        ->,
        thin,
        >=Stealth
    }
]

\node[state] (op144called) at (0,0)
    {Op144\_call};

\node[state] (op155called2) at (2.5,0.8)
    {Op155\_call (2nd)};

\node[state] (op155called) at (2.5,0)
    {Op155\_call};

\node[state] (op69called) at (2.5,-0.8)
    {Op69\_call};

\node[state] (op155latency2) at (5.2,0.8)
    {Op155\_lat (2nd)};

\node[state] (op155latency) at (5.2,0)
    {Op155\_lat};

\node[state] (op69latency) at (5.2,-0.8)
    {Op69\_lat};

\node[state] (op155state2) at (8.0,1.6)
    {D\_state};

\node[state] (op155parallel) at (8.0,0.8)
    {A\_state};

\node[state] (op155state) at (8.0,0)
    {C\_state};

\node[state] (op69state) at (8.0,-0.8)
    {B\_state};

\node[state] (op144exec) at (8.0,-1.6)
    {finish};

\node[state] (op144latency) at (10.8,0)
    {Op144\_latency};

\draw[edge]
    (op144called.east)
    -- (op155called.west);

\draw[edge]
    (op144called.east)
    -- (op155called2.west);

\draw[edge]
    (op144called.east)
    -- (op69called.west);

\draw[edge]
    (op144called.south)
    |- (op144exec.west);

\draw[edge]
    (op155called.east)
    -- (op155latency.west);

\draw[edge]
    (op155latency.east)
    -- (op155state.west);

\draw[edge]
    (op155called2.east)
    -- (op155latency2.west);

\draw[edge]
    (op155latency2.east)
    -- (op155parallel.west);

\draw[edge]
    (op69called.east)
    -- (op69latency.west);

\draw[edge]
    (op69latency.east)
    -- (op69state.west);

\draw[edge]
    (op155latency.east)
    -- (op155parallel.west);

\draw[edge]
    (op155latency2.east)
    -- (op155state2.west);

\draw[edge]
    (op155state.east)
    -- (op144latency.west);

\draw[edge]
    (op155parallel.east)
    -- (op144latency.west);

\draw[edge]
    (op155state2.east)
    -- (op144latency.west);

\draw[edge]
    (op69state.east)
    -- (op144latency.west);

\draw[edge]
    (op144exec.east)
    -- (op144latency.west);

\end{tikzpicture}
}
\caption{Example GCM learned by \sys for Uber's service 50 op 144 from the CRISP trace dataset~\cite{zhang2022crisp}.}%
\label{fig:latency_causal_graph}%
\end{minipage}
\end{figure*}

\fakepara{PFA Encodes Execution Behavior.}
\sys uses a PFA to model an API's execution behaviour when invoking its dependencies.
For instance, PFAs can distinguish between sequential
and concurrent calls from one API to another.
The PFA assigns probabilities to each state's outgoing transitions so that they sum to one. 
These transitions form paths through the PFA that represent possible executions.

\autoref{fig:example_pfa} shows an example PFA learned by \sys for one of the APIs from Uber's CRISP trace dataset~\cite{zhang2022crisp}.
The learned PFA has a start and finish state as well as four internal states that capture the diverse execution behavior
for this API as learned from the traces. The start state serves as the entry point of the request.
As the API serves the request, the request traverses the internal states of the PFA.
The internal states capture downstream calls to other APIs. States $B,C,$ and $D$ make
a sequential single blocking call to their respective APIs. State $A$ makes
two concurrent downstream calls to the same API. 
The finish state
serves as the exit point of the request where the response is generated.
Each request during execution follows exactly one path in the PFA from the start state to the finish state.

\fakepara{GCM Captures Performance Properties.}
\sys includes a GCM in the topology structure of each API that encodes the performance properties of the system.
Consider the PFA in \autoref{fig:example_pfa}. It models an API that can call three downstream APIs. 
Its execution paths have different probabilities, and one state makes two concurrent calls to the same downstream API.
\autoref{fig:latency_causal_graph} shows the causal graph learned by \sys for this API.
To capture probabilistic calls, the causal graph contains ``\codefrag{*\_call}'' nodes which capture whether a specific API call was made as part of the execution.
Each API call's latency is represented as a separate node in the causal graph
and they feed into the latency nodes for each unique state in the PFA. The latency of each state is dependent
on the latencies of all downstream calls made by that state.
Finally, the latency of the main API depends on the latencies of each unique state in the PFA.

\subsection{From Traces to Topology}

\subsubsection{Trace Sanitization - Clock Drift}

One major source of inaccuracy in traces is clock
drift on different physical machines despite periodic clock synchronization.
Each span's start and end times come from local machine timestamps,
so clock drift between two different machines may lead to inconsistent
timestamps.
This results in two problems that \sys sanitizes.

\fakepara{Span overflow and underflow problem.} A child span may appear
to start before its parent or end after it.
In this case, \sys truncates the child span and its descendants
such that their start and end times are always within the range of the parent span.
If the child span's start and end times both precede the parent span's start time,
then \sys completely drops the child span and its descendants.
\sys does not truncate the end times of child spans that have opentelemetry's ``\codefrag{FOLLOWS\_FROM}'' attribute
as these spans represent asynchronous non-blocking operations.

\fakepara{Sibling Overlap.} Two sequential downstream calls may appear concurrent if their spans overlap. 
Two concurrent downstream calls may appear sequential if their spans show no overlap.
Without access to the actual system implementation, there is no definite
way of knowing what is the exact execution order between such sibling calls.
\sys uses a configurable overlap threshold (1ms by default), 
which specifies the tolerated margin of error when determining whether two calls should be considered concurrent.

\subsubsection{Learning PFAs}

\sys uses the sanitized trace dataset to calculate statistical 
information about each service from the traces.
This information includes a list of a service's APIs, the execution time for each API, the probability of every outgoing call, 
and the dependencies for each service. 
\sys uses this information to build a PFA for each API. 
To do so, it processes each trace independently, first converting it into a graph in which spans 
represent individual nodes and parent-child relationships represent directed edges. 
Each span corresponds to an API invocation, and its child spans represent the direct downstream calls made by that API. 
For each span, \sys sorts its child spans by start time and groups calls whose execution intervals overlap. 
Each resulting group represents a state in the PFA: groups containing a single call represent sequential states, 
while groups containing multiple overlapping calls represent concurrent states.

After processing each trace, \sys aggregates the resulting state and transition observations across the entire trace dataset. 
Whenever two states occur consecutively during the execution of an API, \sys records the corresponding state transition.
\sys avoids merging states in the PFA to correctly capture multiple invocations of the same downstream call. 
\sys counts how often each state and transition occurs across all traces. It uses those counts to estimate the PFA's transition probabilities.
Thus, each trace contributes additional observations of the API's execution patterns. 
The final PFA combines these observations to capture the aggregate execution behavior of the system.

\subsubsection{Learning GCMs}

\fakepara{Building the Causal Equation.} \sys uses the built PFA to generate a causal graph for each API and generates a causal
equation for each node in the causal graph. 
For example, \sys learns the following equation for the end-to-end latency of Uber's service 50 op 144,
whose causal graph is shown in \autoref{fig:latency_causal_graph}.
\[
L_{tot} = E + p(A)L_A + p(B)L_B + p(C)L_C + p(D)L_D + N
\]
The equation expresses end-to-end latency as the sum of the work performed locally, $E$, 
the work associated with each PFA state, and a noise component. 
For instance, $L_A$ represents the work done in state $A$, which is incurred with probability $p(A)$ that a request executes state $A$.

\fakepara{Modeling the Local Execution.} \sys collects local execution data while building the PFA.
It estimates local execution time as the time within a span when no downstream call is active.
\sys then learns a model of the local execution from this collected data.
To model the local execution, $E$, \sys provides two options.
\[
E \sim
\left\{
\begin{array}{@{}l@{\quad}l@{}}
\mathcal{N}(\mu, \sigma^2) & \mbox{normal model} \\[3pt]
b_0(u) + \displaystyle\sum_{j=1}^{k} b_j(u)x_j & \mbox{quantile model}
\end{array}
\right.
\]
First option is the normal model in which \sys fits a normal distribution with mean, $\mu$,
and standard deviation, $\sigma$.
Second option is the per-quantile model in which \sys fits a model for each quantile level.
In this model, \sys learns a baseline quantile, $b_0(u)$, 
and contributions from the calling context.
To sample local work, \sys draws a quantile level $u$ uniformly
and evaluates the corresponding equation with the request's context indicators.

\fakepara{Conditioning on Calling Context.}
The calling context of an API can impact both the local work done by the API
and the execution path of the API.
To handle the impact of the calling context on the local work done by the API,
\sys adds a contribution, $b_j(u)$, for each context indicator, $x_j$, at quantile level $u$ in the calling context of the API.
The indicators identify the API's immediate caller and, when useful, its grandparent in the call chain.
Allowing these contributions to vary with $u$ captures changes in the spread and tails of
local execution time as well as its median.
\sys uses the most frequent calling context as the baseline and groups infrequent contexts
with it to avoid fitting effects from insufficient observations.

To handle the impact of the calling context on the execution path of the API,
\sys reconstructs the call chain and the sequence of visited PFA states for each
invocation in the traces. Each observed transition supplies a training observation containing
the current state, the ancestor APIs, and the next state, including termination.
For each state with sufficient observations, \sys fits a multinomial logistic model that
conditions the next-state probabilities on binary ancestor indicators.
\[
p(S) =
\mathrm{softmax}_{s}
\left(
b_{s'} + \sum_j W_{s'j} a_j
\right)
\]
Here, $a_j$ indicates whether ancestor API $j$ appears in the call chain, while the
weight, $W_{s'}$, captures the score for each possible successor.
The softmax converts these scores into a probability distribution over outgoing transitions.
States with insufficient data or no meaningful contextual dependence
retain their original PFA transition probabilities.

\fakepara{Modeling Latent States.}
Calling context alone cannot capture dependencies shared by APIs within the same request,
as unobserved latent variables may jointly influence their execution latencies.
\sys captures these dependencies through a binary latent variable
representing request-level conditions that affect API execution.
\sys infers this variable by clustering local execution times within API--caller groups and identifying consistent patterns across shared requests. 
It then assigns request-level labels based on majority voting across API invocations. 
\sys incorporates the inferred latent variable into the quantile model as an additional indicator, 
allowing the local execution-time distribution to account for unobserved request-level dependencies.

\fakepara{Handling States with Concurrent Downstream Calls.}
The latency of a concurrent state depends on how much its downstream calls overlap.
Taking only the maximum downstream latency assumes complete overlap which may cause deviations from actual execution. 
\sys models partial overlap with the concurrent-share equation.
\[
L_S = \mathrm{max}(L_{c_1},\dots,L_{c_n}) + r*(\Sigma - max)
\]
Here, $\Sigma$ denotes the sum of downstream latencies and $r \in [0,1]$ represents the
fraction of the interval between the maximum and the sum occupied by the observed state latency.
For each observed execution of this state, \sys computes this share by subtracting the
maximum downstream latency from the observed state latency and dividing by the difference
between the sum and the maximum. \sys then learns a distribution over these shares.

\fakepara{Adding Noise.} To handle any other unknown contributors, \sys also fits
a noise parameter, $N$, modeled as normal distribution with mean, $\mu_N$,
and standard deviation, $\sigma_N$. 

\fakepara{Adding New Data Dimensions.}
By default, \sys only captures the latency and the structural execution behavior.
However, users can augment the data dimensions processed by \sys
and update the GCM generation procedure to include these dimensions.
New nodes can be added to the causal graph to represent new dimensions of data and they can be connected
to existing nodes that they influence. For instance, if an operator starts
collecting data on the payload size of different API calls, and the payload
size affects the latency of downstream calls, an edge between the payload
size of the calling service can be added to the vertex representing the
latency of the callee service. Another example is that researchers interested
in a new congestion control algorithm can augment the data dimensions to
include timeout values that are then reflected in the GCM and generated system,
so they can understand how their algorithm behaves in a large-scale microservice.

\subsection{Generating Systems from Topology}

We combine \sys with Blueprint~\cite{anand2023blueprint},
a microservices compiler, to generate a full implementation of the system. 
Specifically, \sys uses the two input specifications required by Blueprint: 
(i) the workflow specification, containing the business logic; and
(ii) the wiring specification, containing the infrastructural components.

\fakepara{Topology to Workflow Specification.} \sys converts topological models 
into workflow specifications that encode performance properties of the system. For each API, \sys converts its
corresponding PFA into a set of local functions to encode PFA states and transitions. 
\sys also encodes a GCM model for the API and links it
to the topology-preserving runtime. All local work for a request is controlled
by the topology-preserving runtime and typically executed in the \codefrag{finish}
state of the PFA.
For certain performance properties, \sys also encodes how
that property should be achieved. 
For example, to achieve a target latency, \sys can run 
matrix multiplications for the target duration. 
Users can also configure their services to sleep or perform memory-bound work to reach the same target.

\fakepara{Selecting a Wiring Specification.} Typically, distributed traces usually do not contain any information
about the specific infrastructural choices of the system such as the choice of RPC framework, the concrete instances
of caches and databases, or features such as retries, timeouts, or load balancers. In the absence of this information,
\sys selects a minimal wiring specification by default.
This specification deploys each service in an independent docker container,
with all the services connected via HTTP, and with tracing enabled for each service.
\sys also exposes hooks through which users can override these default choices.

\fakepara{Realization Choices.} Users can modify the input specifications to customize how individual services are instantiated and implemented, 
tailoring the generated application to the requirements of an experiment. 
For instance, experiments concerned only with preserving latency can realize local service work as sleep operations, 
while those that also evaluate resource usage can use computationally representative dummy workloads, such as matrix multiplications. 
This flexibility allows users to control the fidelity of service implementations 
along different dimensions without changing the application's overall structure.
 
\begin{table}[t]
\centering
\small
\begin{tabularx}{\linewidth}{lX}
\toprule
\textbf{API} & \textbf{Description} \\
\midrule
\codefrag{AddPartition} & Adds a new service \\
\codefrag{RemovePartition} & Removes a service \\
\codefrag{MergePartitions} & Combines two services into one \\
\codefrag{AddNode} & Adds an API from a service \\
\codefrag{RemoveNode} & Removes an API from a service \\
\codefrag{AddEdge} & Adds a new call between two APIs \\
\codefrag{RemoveEdge} & Removes a call between two APIs \\
\bottomrule
\end{tabularx}
\caption{Topology Modification Library}
\label{tab:topo_intervention}
\end{table}

The user can also apply
custom modifications to the topology through a set
of modification primitives. 
\autoref{tab:topo_intervention} shows the API of \sys's topological
modification library. These interventions are useful
for experiments that require a wide variety of system structure such
as the size of the call graph, width of the fan-in, or for 
downscaling a large system into a resource-contrained deployment environment.

\fakepara{Interventions.} As part of interventions, users either introduce or remove infrastructural components to study their impact on system behavior. 
These interventions are particularly useful for ``what-if'' analyses that investigate the performance implications of alternative infrastructure configurations.
For example, an experiment to analyse the performance of a new RPC framework
would directly modify the choice of the RPC framework in the wiring specification
of the system.

\subsection{Topology Preserving Runtime}

Each API leverages the causal equation learned by
\sys to drive system execution in a way that resembles the
original system behavior. 
For example, the runtime samples the GCM at each API
to obtain values such as the execution time or
the payload size for outgoing messages. These samples are conditioned
on the causal relationships encoded in the GCM, allowing the system
to better capture dependencies than sampling from the observed distributions.

\fakepara{Live Predictions.} Using the causal equations, \sys makes predictions about how much work needs to be done locally.
To ensure consistency with the learned causal model, \sys uses the predictions from downstream calls to ensure that
the local predictions match expected behavior.

\fakepara{Causal Baggage Propagation.} The causal graphs of APIs require measurements made higher up or predictions made lower down in the call
chain that are not directly measurable at that API. To ensure that all
the relevant information is correctly propagated by upstream nodes to the downstream nodes and vice versa, \sys uses
baggage propagation~\cite{mace2018universal} to propagate the required information. \sys can compile
and inject the exact code for adding the causal data into the baggage and propagate it
downstream or upstream along with the request because the dependency graph is known at generation time.

\fakepara{Handling Deviations.} 
During the system execution, systems may deviate from the expected behavior of the system
due to differences in the operating conditions. %
\sys provides two ways of handling such deviations that a user can select from.
First method is live corrections at runtime. In this mode, the runtime at each API
dynamically changes the local work that the API does to preserve the desired performance property.
For example, to keep the API's latency distribution similar to the learned model, 
the local runtime may dynamically change the amount of work done locally. 
This mode is useful for experiments which require representative latency distributions.
Second method is a one-shot recalibration where \sys deploys the generated system in its target environment, 
collects tracing data to characterize how its performance deviates from the learned model,
and then updates the learned model to add a new parameter which captures these deviations.
This mode is useful for experiments that perform ``what-if'' analyses as it first accounts for deviations arising from the target execution environment. 
Consequently, users can evaluate the impact of targeted interventions against a recalibrated baseline, thus isolating
their individual impact on overall system behavior.
\section{Implementation}%
\label{sec:impl}

\sys is implemented in a total of 7.6$K$ lines of code.
Of these, 6.6$K$ are written in Go and implement
trace sanitization, PFA generation, intervention library,
and \sys integration with Blueprint.
This part of the implementation is purely artisanal and
was developed without the help of any coding agents.
The remaining 1$K$ lines of code are Python code that implement
the training and fitting of the GCM learned by \sys.
This part of the implementation was developed using the assistance
of a coding agent.

\begin{algorithm}[t]
\small
\caption{Greedy service downscaling}
\label{alg:downscale}
\begin{algorithmic}[1]
\Require Topology $T$; integer target $k\geq 1$; API cap $L$ ($L\leq 0$ means unlimited)
\Ensure Updated topology $T'$; it may retain more than $k$ services if no merge is feasible
\State $M\gets NewTopologyModifier(T)$
\Comment{Initialize API graph and services}
\State Propagate any initialization error
\If{$k>|M.\parts|$}
  \State \Return $M.RegenerateUpdatedTopology()$
\EndIf
\While{$|M.\parts|>k$}
  \State $I\gets$ partition IDs in ascending lexicographic order
  \State $R\gets[\,]$
  \For{each pair $(p,q)$ in $I$ with $p.\mathrm{Id}<q.\mathrm{Id}$}
    \State $c\gets Cost(p,q)$
    \State Append $(c,p,q)$ to $R$
  \EndFor
  \State Sort $R$ by descending $c$, then ascending $p.\mathrm{Id}$, then ascending $q.\mathrm{Id}$
  \State $(p^*,q^*)\gets\bot$
  \For{each $(c,p,q)$ in $R$ in ranked order}
    \If{$L\leq 0$ \textbf{or} $|\vertices(p)|+|\vertices(q)|\leq L$}
      \State $(p^*,q^*)\gets(p,q)$
      \State \textbf{break}
    \EndIf
  \EndFor
  \If{$(p^*,q^*)=\bot$}
    \State \textbf{break} \Comment{Return the partial reduction}
  \EndIf
  \State $M.\primitive{MergePartitions}(p^*.\mathrm{Id},p^*.\mathrm{FullId},$
  \Statex \hspace{\algorithmicindent}\hspace{\algorithmicindent}$q^*.\mathrm{Id},q^*.\mathrm{FullId})$
\EndWhile
\State \Return $M.RegenerateUpdatedTopology()$
\Comment{Propagate any regeneration error}
\end{algorithmic}
\end{algorithm}

\fakepara{Downscaling.} We expect most users to benefit from downscaling, 
which lets them run experiments with large systems on small testbeds.
We implement a greedy merge-based downscaling algorithm, shown in \autoref{alg:downscale},
using the operations from \autoref{tab:topo_intervention}.
The algorithm accepts as input the target number of services. Then, for each pair
of services in the topology, it ranks the pairing based on the number of edges between the
services. The algorithm greedily merges services that have the most number of edges between them
and continues to merge services until it hits the target number of services.
While this is a simple downscaling algorithm, it demonstrates that the topological
intervention library provided by \sys can be used to implement interventions.
More complicated downscaling algorithms, such as Mewbie~\cite{satish2025mewbie}, 
can also be implemented with \sys. %
\section{Evaluation}%
\label{sec:eval}

Our evaluation answers the following questions:

\begin{compactitem}
    \item Can \sys preserve properties of original systems in generated replicas from traces? (\autoref{sec:eval_cloning})
    \item Can \sys enable configurable experiments on production-level systems? (\autoref{sec:eval_tracing})
    \item Does an intervention on a \sys replica predict the same intervention on the original? (\autoref{sec:eval_whatif})
    \item Does the realization depend on the experiment? (\autoref{sec:eval_realization})
    \item What is the cost of using \sys? (\autoref{sec:eval_cost})
\end{compactitem}

\subsection{Experimental Setup}

We evaluate \sys with five applications that span controlled microbenchmarks,
an open-source application, and traces from a production deployment.

\fakepara{Apollo.}
Apollo is a configurable six-service application that we implement to isolate
\sys's ability to reproduce request control flow. We configure the ordering of
sibling downstream calls to be serial, concurrent, mutually exclusive, or a
mixture of these patterns. Independently, we configure the probability with
which each downstream call executes. This lets us test both deterministic
executions, in which every eligible call occurs, and stochastic executions that
produce several distinct end-to-end latency modes.

\fakepara{Hotel Reservation \& TrainTicket.}
We use the Hotel Reservation application from
DeathStarBench~\cite{gan2019open} and TrainTicket~\cite{zhou2018poster} for controlled experiments. 
Our ground-truth deployment uses their respective Blueprint ports~\cite{anand2023blueprint}; because \sys also generates applications
through Blueprint, this choice minimizes implementation differences unrelated to the models learned by \sys. 

\fakepara{Uber.}
We use the anonymized
distributed traces released with CRISP~\cite{zhang2022crisp}. This dataset describes a large production system for which
the original implementation is unavailable. We therefore treat the traces as
the ground truth and generate an executable application from them. 
Our experiments report results for \codefrag{service43},
\codefrag{operation102}.

\fakepara{Alibaba.} We use the traces released in 2021~\cite{luo2021characterizing}.
This dataset contains deployment information about the Alibaba system.
We only use the call graphs part of this dataset. These call graphs
contain explicitly labeled data store operations which we use for
our scalability case study for Aletheia~\cite{ferreira2026aletheia}.

\fakepara{Hardware and Workload Setup.}
All experiments use a cluster comprising eight machines, each with four Intel Xeon E7-8857V2
processors, 48 cores and 1.5 TB RAM. We deploy each service
in a separate container. We use a simple open-loop work-
load generator that can be configured to exercise APIs of
the generated system with a specified request rate and API
distribution. For our experiments, we use the following
request rates: (i) Apollo - 10$k$ reqs/s, (ii) Hotel Reservation - 20$k$ reqs/s;
(iii) TrainTicket - 1$k$ reqs/s;
and (iv) Uber - 3$k$ reqs/s.
The workload generator runs on a separate physical machine to
minimize any perturbations to the target systems.

\subsection{System Cloning \& Downscaling}
\label{sec:eval_cloning}

\if \ANON 1

\begin{figure}[t]
\centering%
\begin{subfigure}{0.49\linewidth}%
\includegraphics[scale=\evalsubfigscale]{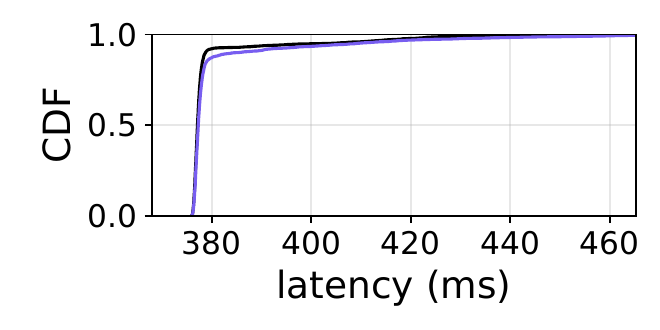}%
\caption{Serial}%
\end{subfigure}%
\begin{subfigure}{0.49\linewidth}%
\includegraphics[scale=\evalsubfigscale]{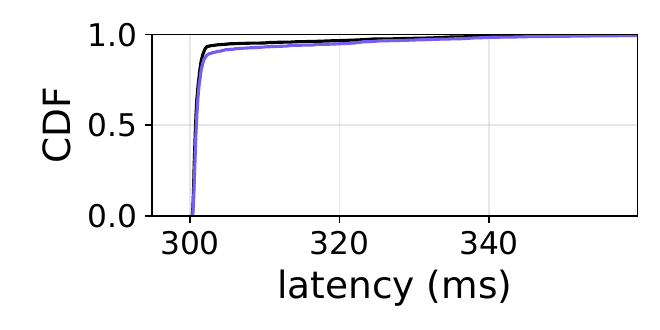}%
\caption{Concurrent}%
\end{subfigure}%

\begin{subfigure}{0.49\linewidth}%
\includegraphics[scale=\evalsubfigscale]{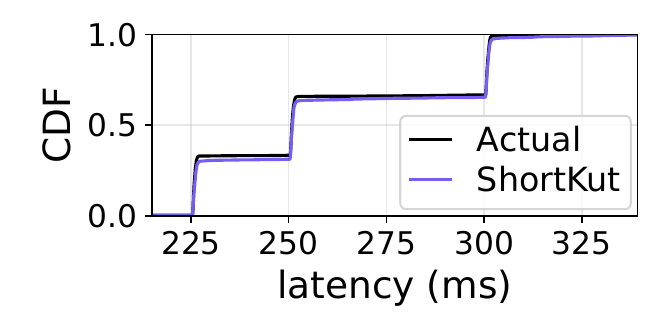}%
\caption{Mutually Exclusive}%
\end{subfigure}%
\begin{subfigure}{0.49\linewidth}%
\includegraphics[scale=\evalsubfigscale]{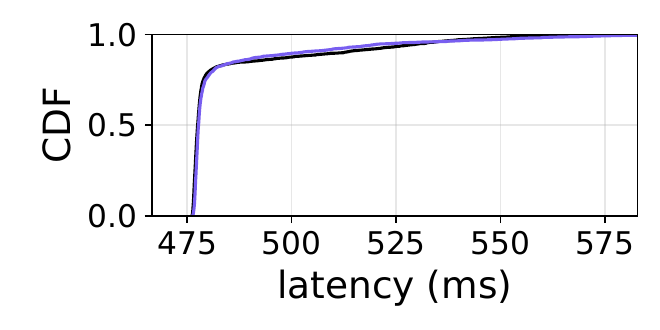}%
\caption{Mixed}%
\end{subfigure}%
\caption{Apollo clone generated by \sys reproduces the original system's latency 
distribution for different downstream call patterns executed with probability 100\%}%
\label{fig:apollo100_clone}%
\end{figure}

\begin{figure}[h]
\centering%
\begin{subfigure}{0.49\linewidth}%
\includegraphics[scale=\evalsubfigscale]{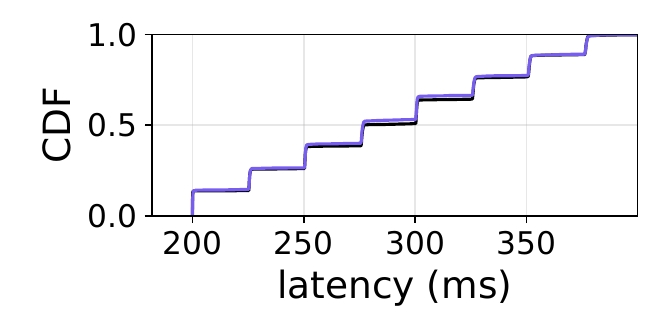}%
\caption{Serial}%
\end{subfigure}%
\begin{subfigure}{0.49\linewidth}%
\includegraphics[scale=\evalsubfigscale]{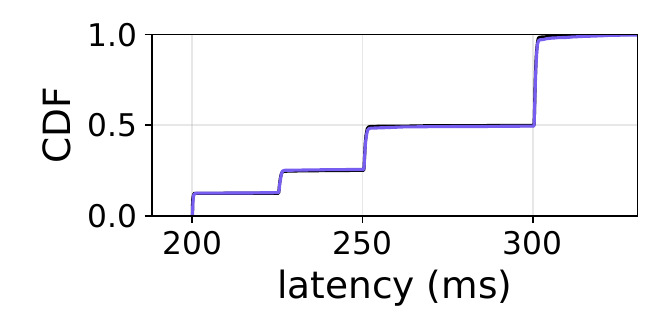}%
\caption{Concurrent}%
\end{subfigure}%

\begin{subfigure}{0.49\linewidth}%
\includegraphics[scale=\evalsubfigscale]{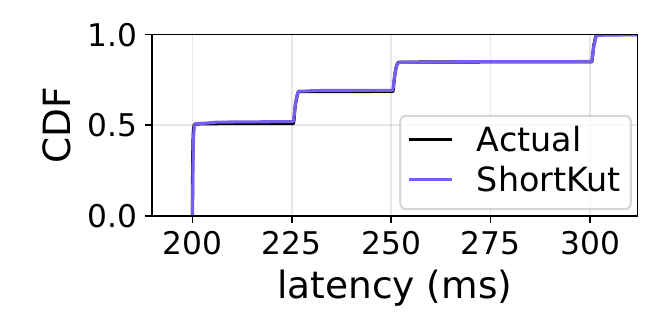}%
\caption{Mutually Exclusive}%
\end{subfigure}%
\begin{subfigure}{0.49\linewidth}%
\includegraphics[scale=\evalsubfigscale]{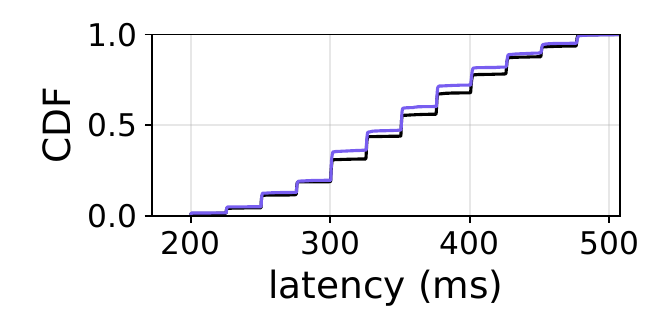}%
\caption{Mixed}%
\end{subfigure}%
\caption{Apollo clone generated by \sys reproduces the original system's latency 
distribution for different downstream call patterns executed with probability 50\%}%
\label{fig:apollo50_clone}%
\end{figure}

\else

\begin{figure}[t]
\centering%
\begin{subfigure}{0.49\linewidth}%
\includegraphics[scale=\evalsubfigscale]{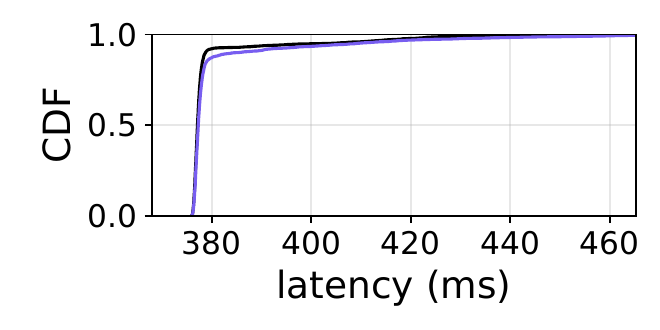}%
\caption{Serial}%
\end{subfigure}%
\begin{subfigure}{0.49\linewidth}%
\includegraphics[scale=\evalsubfigscale]{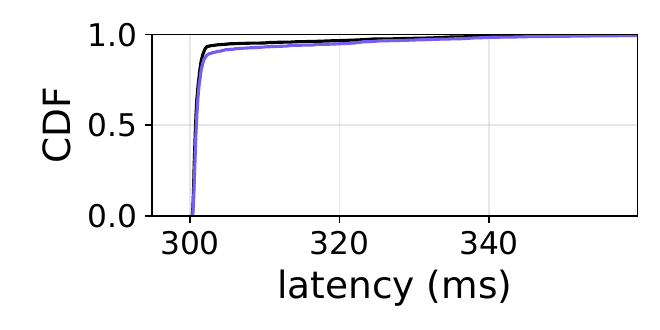}%
\caption{Concurrent}%
\end{subfigure}%

\begin{subfigure}{0.49\linewidth}%
\includegraphics[scale=\evalsubfigscale]{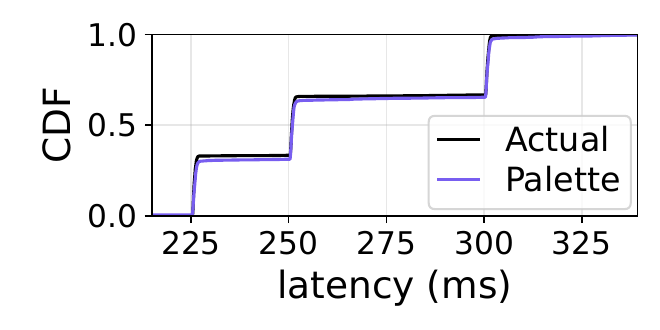}%
\caption{Mutually Exclusive}%
\end{subfigure}%
\begin{subfigure}{0.49\linewidth}%
\includegraphics[scale=\evalsubfigscale]{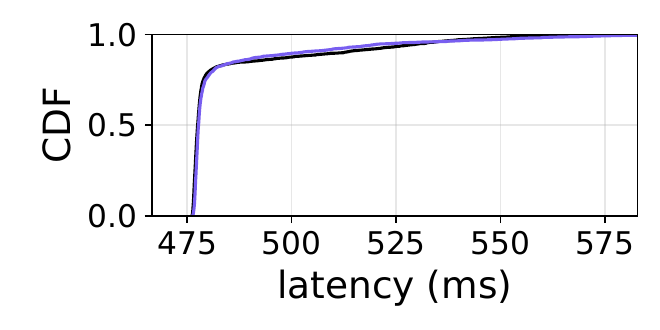}%
\caption{Mixed}%
\end{subfigure}%
\caption{Apollo clone generated by \sys reproduces the original system's latency 
distribution for different downstream call patterns executed with probability 100\%}%
\label{fig:apollo100_clone}%
\end{figure}

\begin{figure}[h]
\centering%
\begin{subfigure}{0.49\linewidth}%
\includegraphics[scale=\evalsubfigscale]{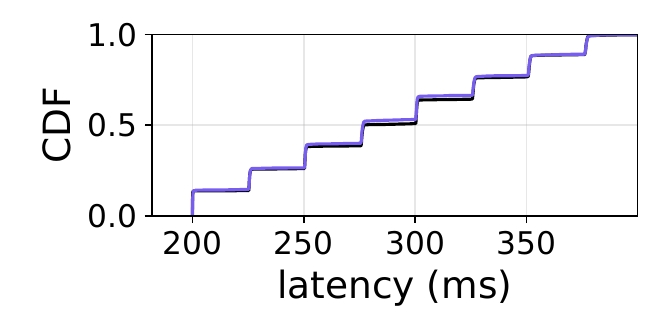}%
\caption{Serial}%
\end{subfigure}%
\begin{subfigure}{0.49\linewidth}%
\includegraphics[scale=\evalsubfigscale]{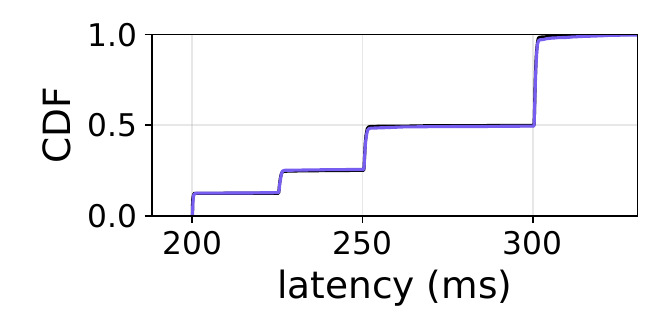}%
\caption{Concurrent}%
\end{subfigure}%

\begin{subfigure}{0.49\linewidth}%
\includegraphics[scale=\evalsubfigscale]{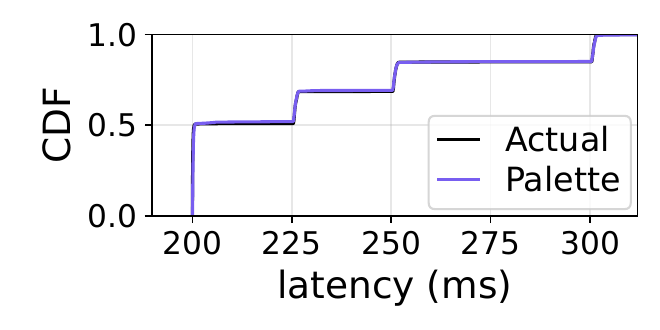}%
\caption{Mutually Exclusive}%
\end{subfigure}%
\begin{subfigure}{0.49\linewidth}%
\includegraphics[scale=\evalsubfigscale]{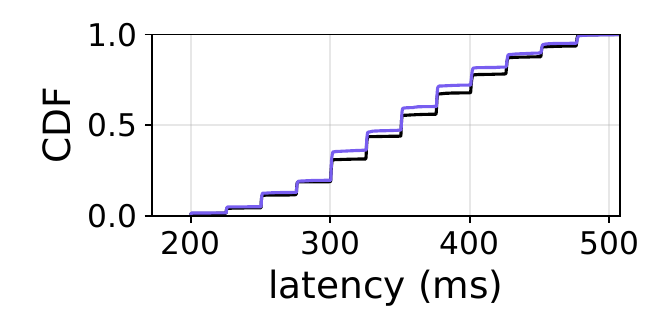}%
\caption{Mixed}%
\end{subfigure}%
\caption{Apollo clone generated by \sys reproduces the original system's latency 
distribution for different downstream call patterns executed with probability 50\%}%
\label{fig:apollo50_clone}%
\end{figure}

\fi

In this section, we show that \sys can preserve the properties
of the original system in the cloned variants generated by \sys.
For this experiment, we preserve the end-to-end latency distribution
of individual APIs.

\fakepara{Apollo Cloning.} We collect execution traces from Apollo under two configurations: 
one in which all downstream calls are always executed (100\% probability), 
and another in which each downstream call is executed with 50\% probability. 
We use these traces to generate corresponding applications with \sys.
\autoref{fig:apollo100_clone} compares the end-to-end latency distribution of Apollo for the first configuration and its \sys clone. 
\sys closely reproduces the concurrent
distribution and the three modes of the mutually exclusive configuration. 
These results show that
the generated application respects whether sibling calls contribute a maximum,
a sum, or a choice of downstream latencies.
\autoref{fig:apollo50_clone} compares the end-to-end latency of Apollo for the second configuration and its \sys clone.
The latency distributions become step-like as
each request can now execute a different subset of downstream calls. 
\sys's clone reproduces both the locations of
these latency modes and their respective probability distribution. 
Thus, \sys captures both the ordering of downstream calls
and the probabilities governing whether those calls occur.

\if \ANON 1

\begin{figure}%
\centering%
\includegraphics[width=\linewidth]{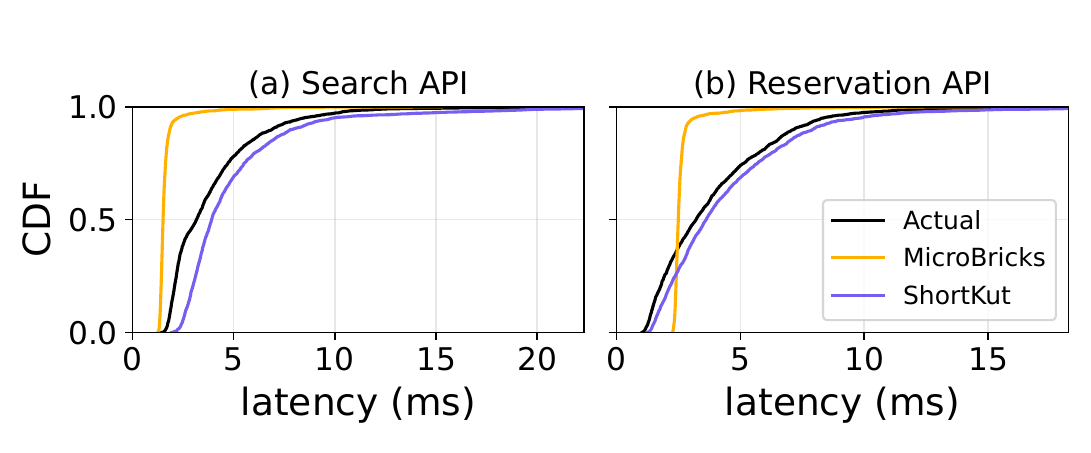}%
\caption{\sys matches both APIs' latencies by preserving serial calls for HotelReservation unlike MicroBricks.}
\label{fig:hotel_clone}%
\end{figure}

\else

\begin{figure}%
\centering%
\includegraphics[width=\linewidth]{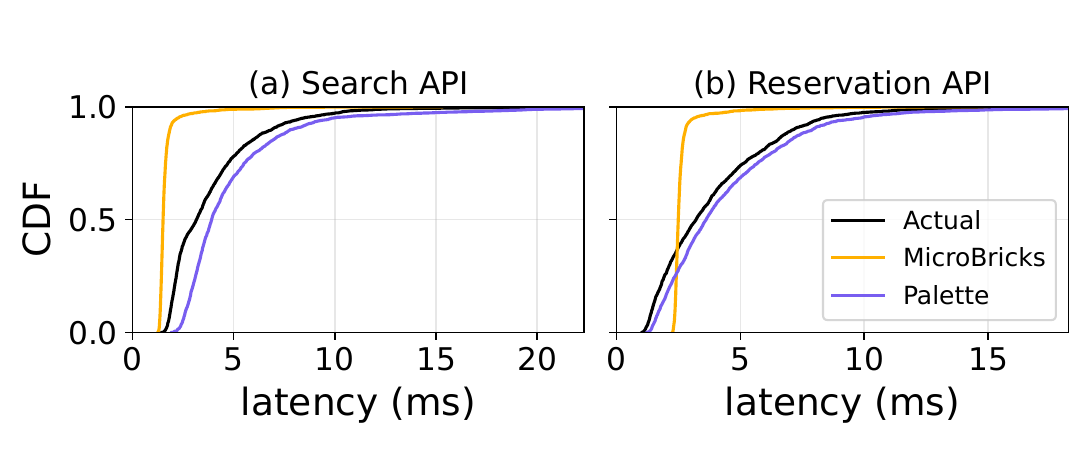}%
\caption{\sys matches both APIs' latencies by preserving serial calls for HotelReservation unlike MicroBricks.}
\label{fig:hotel_clone}%
\end{figure}

\fi

\fakepara{Hotel Reservation Cloning.}
We next execute the Hotel Reservation application with an open-loop
workload generator and collect traces for the \codefrag{Search}
and \codefrag{Reservation} APIs. We then use the collected traces
to generate a corresponding application with \sys.
\autoref{fig:hotel_clone} compares the end-to-end latency distributions of the
original Hotel Reservation APIs with applications generated by MicroBricks and
\sys. For both Search and Reservation, the \sys curve follows the original
distribution across the body and tail. MicroBricks instead concentrates most
requests at substantially lower latencies because it executes sibling
downstream calls concurrently, even when the original application executes
them in sequence. Preserving request control flow therefore makes the \sys
clone suitable for latency experiments for which a structurally similar, but
systematically faster, clone would not be representative.

\if \ANON 1

\begin{figure}%
\centering%
\includegraphics[scale=\evalgraphscale]{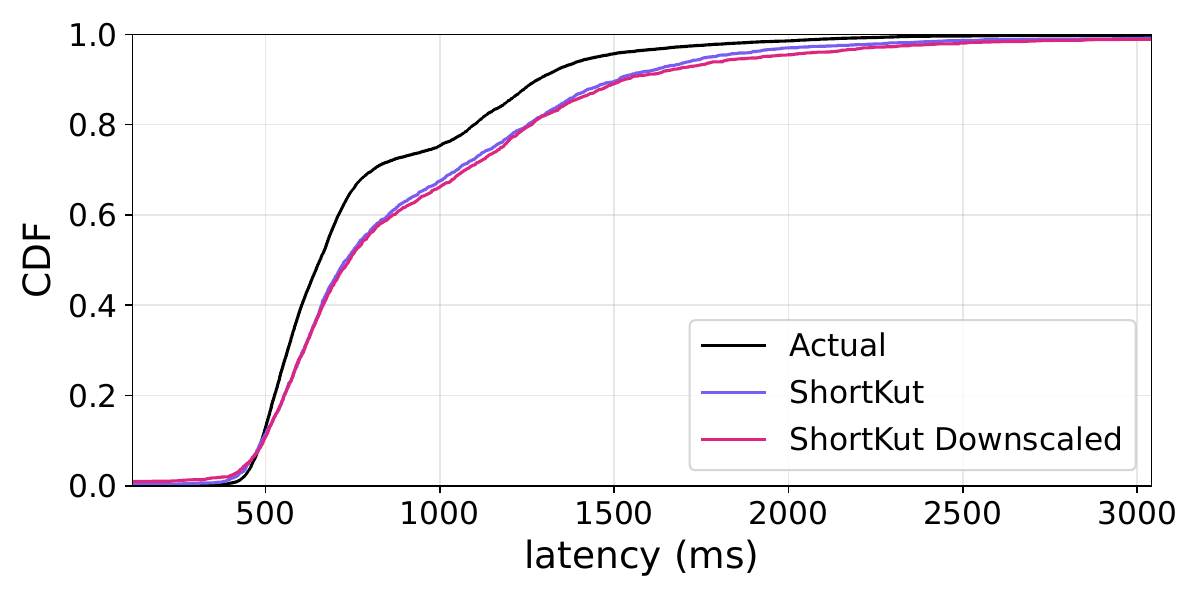}%
\caption{Downscaling the Uber clone to 14 containers mostly preserves its latency distribution.}
\label{fig:uber_downscaled_clone}%
\end{figure}

\else

\begin{figure}%
\centering%
\includegraphics[scale=\evalgraphscale]{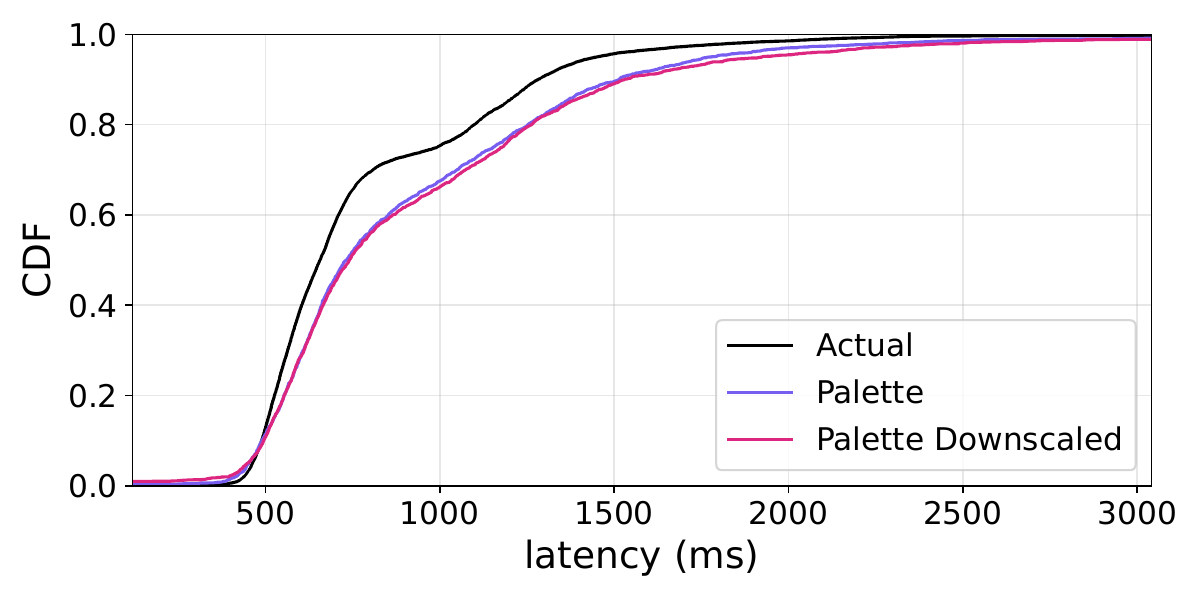}%
\caption{Downscaling the Uber clone to 14 containers mostly preserves its latency distribution.}
\label{fig:uber_downscaled_clone}%
\end{figure}

\fi

\fakepara{Uber Downscaling and Cloning.}
We use the released traces from Uber's CRISP artifact~\cite{zhang2022crisp}
as the input to \sys and generate a corresponding application.
We also generate a downscaled variant of the system so that the application
fits a smaller testbed of 14 containers.
\autoref{fig:uber_downscaled_clone} compares the CRISP trace distribution with
both the full \sys clone and a clone downscaled to fit a
smaller testbed of 14 target containers. The two generated distributions nearly overlap, showing that
downscaling preserves the behavior of the target API. Both clones reproduce
the broad latency range and long tail in the trace data, although they are
slower through the middle of the distribution and do not reproduce the
pronounced shoulder of the original curve exactly. Hence, downscaling adds
little error beyond the approximation already introduced when cloning this
production trace.

\subsection{Production Scale Experiments}
\label{sec:eval_tracing}

\if \ANON 1

\begin{figure*}[t]%
\centering%
\includegraphics[width=\linewidth]{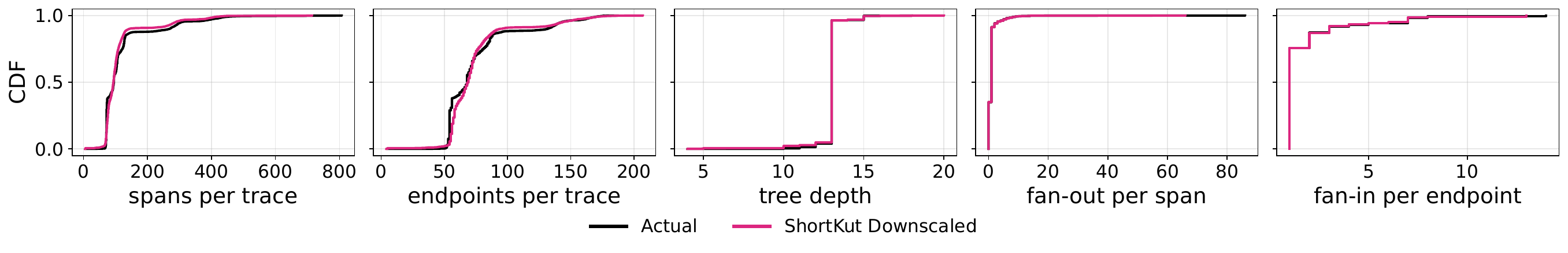}%
\caption{\sys preserves structural properties of the original system (Uber)}%
\label{fig:uber_structure}%
\end{figure*}

\else

\begin{figure*}[t]%
\centering%
\includegraphics[width=\linewidth]{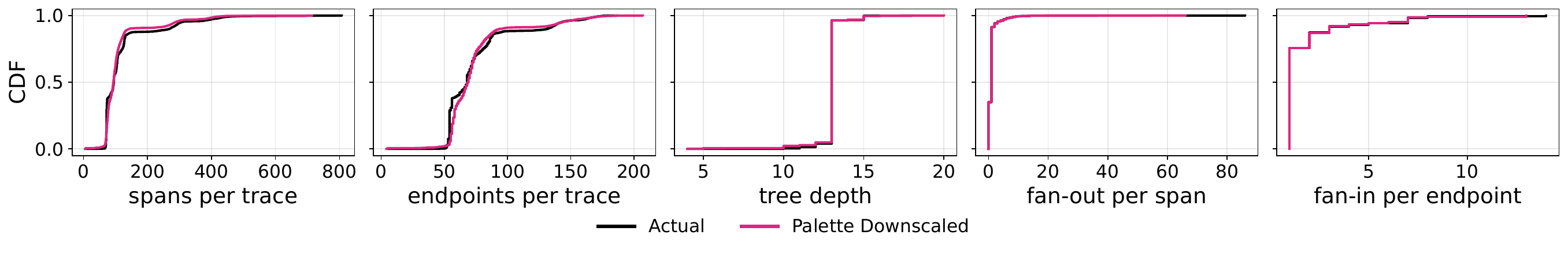}%
\caption{\sys preserves structural properties of the original system (Uber)}%
\label{fig:uber_structure}%
\end{figure*}

\fi

\fakepara{Tracing Infrastructure.} In this case study, we consider the scenario where a researcher is building
new tracing infrastructure and wishes to evaluate how well
the new infrastructure can handle production-level workloads.
A concrete example of this is Hindsight~\cite{zhang2023benefit}.
Evaluating such infrastructure requires that the target system
produces the structural properties of representative distributed executions.
For instance, the number of spans in a trace determins the volume
of trace data generate per request, while the number of endpoints,
call-tree depth, and fan-out and fan-in patterns influence the distribution
of intrsumentation events and the complexity of reconstructing traces across services.

We configure \sys to generate a downscaled version of Uber and
preserve the structural properties observed in the original traces.
Specifically, we choose to preserve the end-to-end distribution of the following properties:
(i) spans per trace: captures the total volume of tracing data;
(ii) endpoints per trace: captures the diversity of APIs involved;
(iii) tree depth: captures the call depth;
(iv) fan-out per span: captures the downstream operations;
(v) fan-in per operation: captures the upstream dependencies.
We compare the distributions of these properties in the generated system
with the distributions originally observed in the traces used by \sys.
\autoref{fig:uber_structure} shows that \sys preserves the distributions of these
structural properties in the generated system.

\fakepara{Data Integrity Violations.} In this case study, we consider the scenario where a researcher
is building techniques for finding data integrity violations in microservice systems
and wish to evaluate how the technique would work on large production systems.
A concrete example of this is Aletheia~\cite{ferreira2026aletheia}.
Evaluating such techniques requires preserving datastore operations in the call
graph and then realizing different versions of the system where certain versions
are realized to have data integrity violations. 

We configure \sys to generate a full scale version and a reduced scale version with 1000 services of Alibaba
and preserve the size of the system along with the data store operations.
We realize each system with Referential Integrity violations from concurrent operations (RI-2 in Aletheia)
at 50 different locations. We disable GCM fitting for this case as performance properties do not
need to be preserved. We then execute Aletheia on both generated systems.
In both cases, Aletheia finds all the violations. For the reduced version, Aletheia takes a total of
1069 seconds and for the full version, Aletheia takes a total of 18 hours,
which is 56.26$\times$ longer than the biggest application in the Aletheia paper.

Both of these case studies show that \sys can generate customzied benchmark systems
from production-level distributed traces. This shows that \sys addresses a real need
as \sys would have been used by both authors of Hindsight and Aletheia if it existed and eliminated
the need of the authors to generate their own application generators.

\subsection{What-If Latency Injection Analysis}
\label{sec:eval_whatif}

\if \ANON 1

\begin{figure}[t]%
\includegraphics[width=\linewidth]{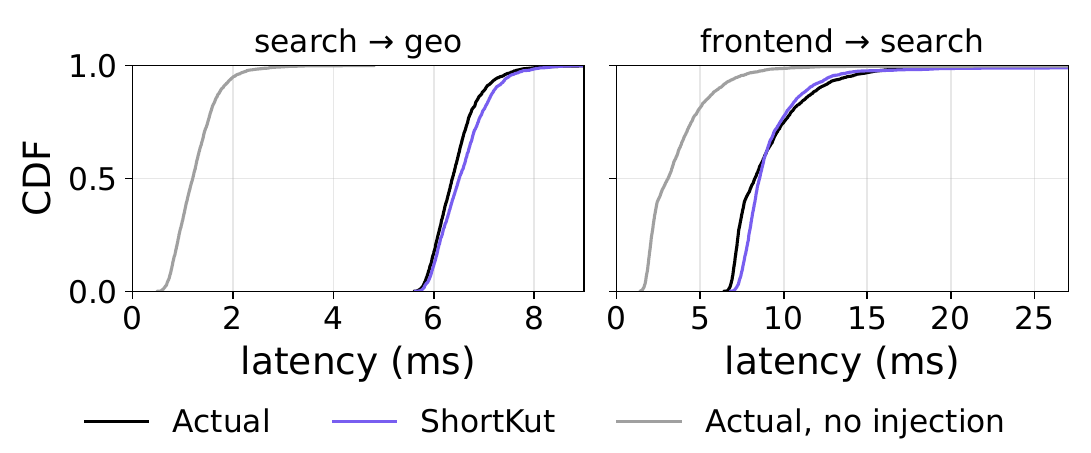}%
\caption{\sys preserves the causal relationships to enable what-if analysis for latency injection in Hotel Reservation}%
\label{fig:whatif_hotel}%
\end{figure}%

\else

\begin{figure}[t]%
\includegraphics[width=\linewidth]{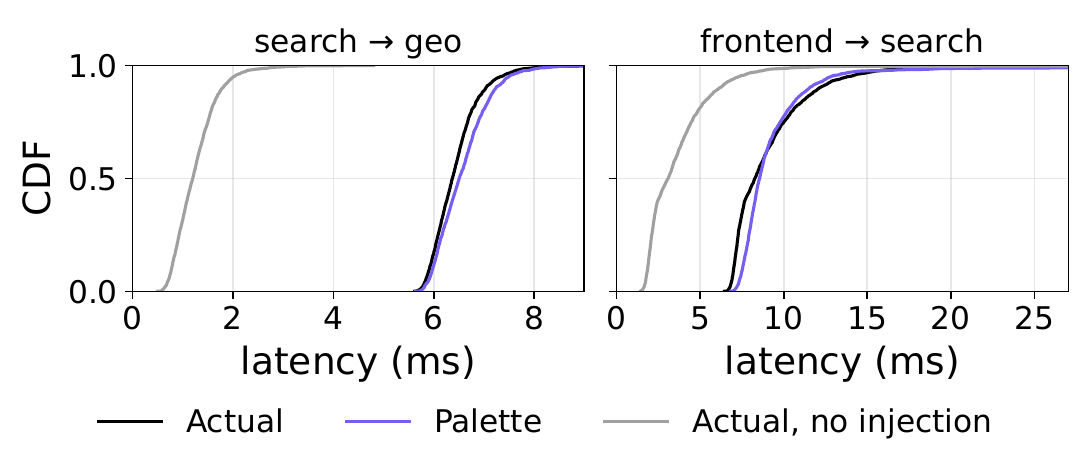}%
\caption{\sys preserves the causal relationships to enable what-if analysis for latency injection in Hotel Reservation}%
\label{fig:whatif_hotel}%
\end{figure}%

\fi

\if \ANON 1

\begin{figure*}[t]%
\centering%
\includegraphics[width=\linewidth]{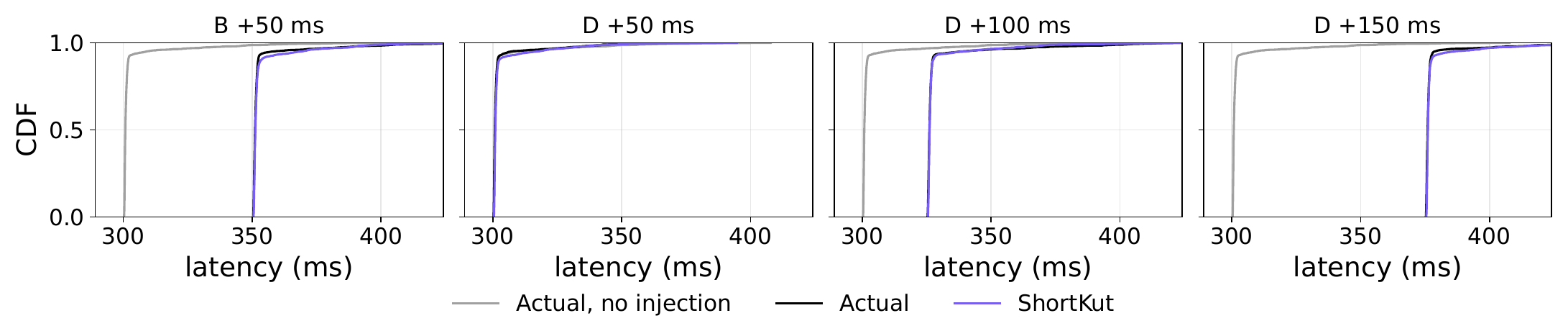}%
\caption{\sys preserves the causal relationships to enable what-if analysis for latency injection in Apollo}%
\label{fig:whatif_apollo}%
\end{figure*}

\else

\begin{figure*}[t]%
\centering%
\includegraphics[width=\linewidth]{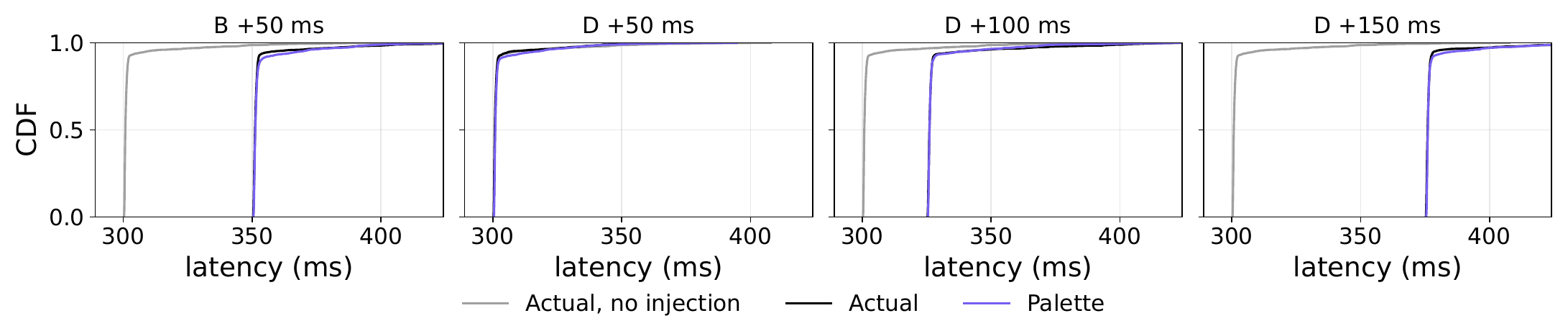}%
\caption{\sys preserves the causal relationships to enable what-if analysis for latency injection in Apollo}%
\label{fig:whatif_apollo}%
\end{figure*}

\fi

In this case study, we consider the scenario where a researcher is building
new algorithms or techniques which involve interventions targeted at
individual components, such as reducing service latency, allocating additional resources,
or other changes that can improve a desired end-to-end performance property.
Understanding the impact of such interventions requries what-if analysis:
evaluating how these changes affect application-level performance.
However, predicting the impact of an intervention requires preserving
the causal relationships that govern how the behavior of an individual component
can influence end-to-end performance.

For this case study, we configure \sys to generate replica versions of
two applications, Apollo and Hotel Reservation. We omit Uber
as we do not have access to the ground truth system and thus will not be
able to verify the veracity of the results from the replica system.
For each application, we compare: the original application,
the original application with injected latency, and a replica
generated by \sys with traces collected from the original application.

\fakepara{Hotel.} We use Hotel Reservation to examine whether \sys
preserves latency propagation across multiple service tiers.
We inject additional latency of 5ms
into one of the leaf services, specifically the \codefrag{Geo} service.
This service is on the critical path of the \codefrag{search} API
which contains the call chain from the \codefrag{Frontend}
to the \codefrag{Search} service and finally to \codefrag{Geo} service.
\autoref{fig:whatif_hotel} shows that the \sys-generated replica correctly captures the impact of the additional latency
on the end-to-end latency distribution of both the mid-tier service (\codefrag{Search})
and the top-tier service (\codefrag{Frontend}). This shows that \sys can capture
the causal relationships for systems with multiple tiers and deep call stacks.

\fakepara{Apollo.} We configure Apollo such that service A makes three concurrent
downstream calls to services B, C, and D with each downstream call doing
100ms, 50ms, and 25ms amount of work respectively. Service A does a total of
200ms local work. Given this configuration, we know that the service A and service B
are on the critical path of an incoming request whereas services C and D are not.
We first inject an additional 50,ms of latency into B. 
Since B is on the critical path, this intervention increases end-to-end latency by the same amount. 
We then apply the same intervention to D but notice that this does not impact
the end-to-end latency as this injection is not enough to switch the critical path
from service B to service D.  
However, this changes when the injected latency exceeds 75ms
and service D replaces service B on the critical path.
As shown in \autoref{fig:whatif_apollo}, the \sys-generated replica reproduces
these behaviors faithfully. In particular, it captures the addition of latency
on the critical path, masking of injected latency on non-critical path operations,
change in critical path due to injected latency.

\subsection{Impact of Realization Choices}
\label{sec:eval_realization}

\if \ANON 1

\begin{figure}[t]%
\centering%
\includegraphics[width=\linewidth]{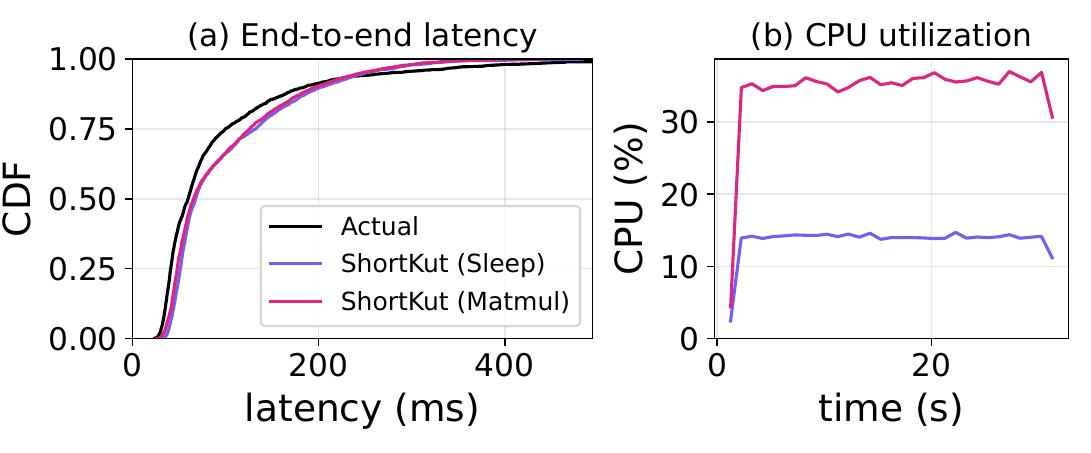}%
\caption{Different realizations (sleep, matmul) for TrainTicket
preserve latency, but have different resource consumption.}%
\label{fig:train_sleep_matmul}%
\end{figure}

\else

\begin{figure}[t]%
\centering%
\includegraphics[width=\linewidth]{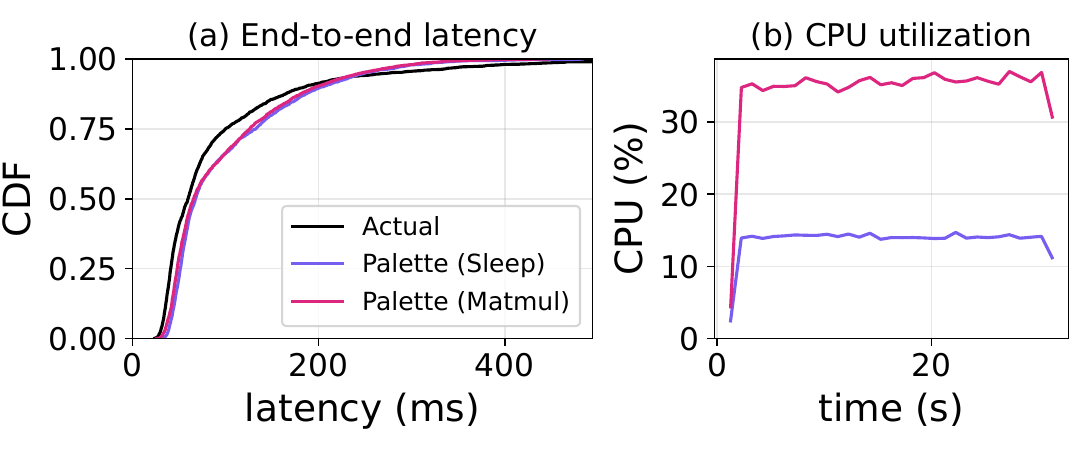}%
\caption{Different realizations (sleep, matmul) for TrainTicket
preserve latency, but have different resource consumption.}%
\label{fig:train_sleep_matmul}%
\end{figure}

\fi

\fakepara{Autoscaling.} In this case study, we consider the scenario where a researcher wishes to evaluate
autoscaling policies. A concrete example is Agar~\cite{deshpande2026agar}, which uses per-service
CPU utilization and end-to-end latency SLOs to determine resource allocations and number of replicas
for each service.
Consequently, evaluating Agar requires representative systems that reproduce both the latency
and resource consumption characteristics. In particular, preserving latency alone may
be insufficient as different CPU demands can lead to different scaling decisions and resource allocations~\cite{saxena2026galileo}.

We configure two versions of the TrainTicket application that both preserve end-to-end latency using \sys with different realizations: 
one where the service sleeps for
a target amount of time and another where the service performs matrix multiplication to additionally utilize resources.
For both \sys-generated versions, we measure the end-to-end latency and the full CPU utilization of the system.
\autoref{fig:train_sleep_matmul} shows how the realization choices can lead to different behaviors.
The latency graph shows that both generated versions preserve the end-to-end latency
but CPU utilization shows that the version that uses matrix multiplications
for local work has significantly higher CPU utilization than the version that uses sleep.
These differences can translate into different autoscaling decisions and resource allocations.
This demonstrates that while different realizations can preserve the same end-to-end latency, 
they can produce markedly different resource consumption. 
Consequently, the choice of realization must account for the experimental objectives, 
as it can affect conclusions drawn from evaluations beyond the performance property being preserved by \sys.

\subsection{\sys! But at what Cost?}
\label{sec:eval_cost}

\if \ANON 1

\begin{figure*}[t]%
\centering%
\includegraphics[width=0.95\linewidth]{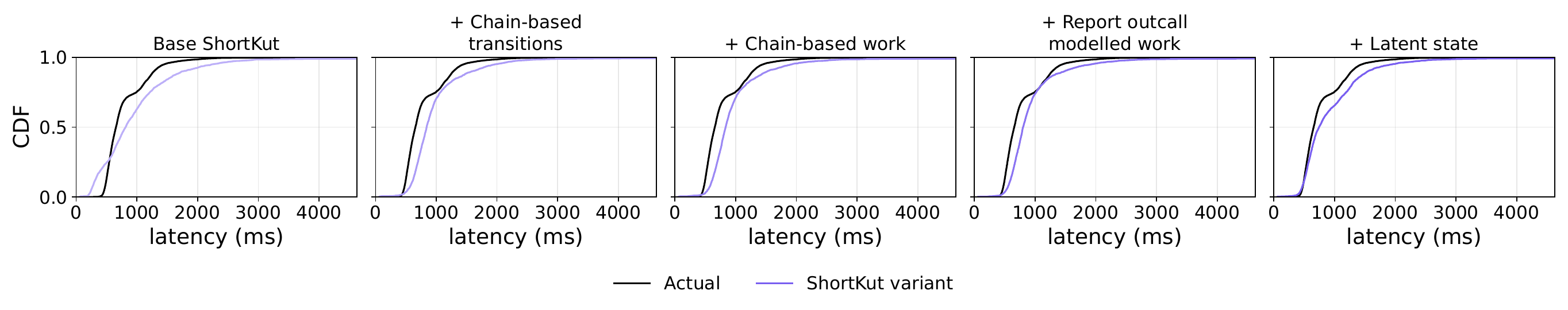}%
\vspace{-3mm}%
\caption{Modelling choices ablation for Uber cloning. Modeling dependencies within requests improves the latency fit.}%
\label{fig:uber_ablations_panel}%
\vspace{-3mm}%
\end{figure*}

\else

\begin{figure*}[t]%
\centering%
\includegraphics[width=0.95\linewidth]{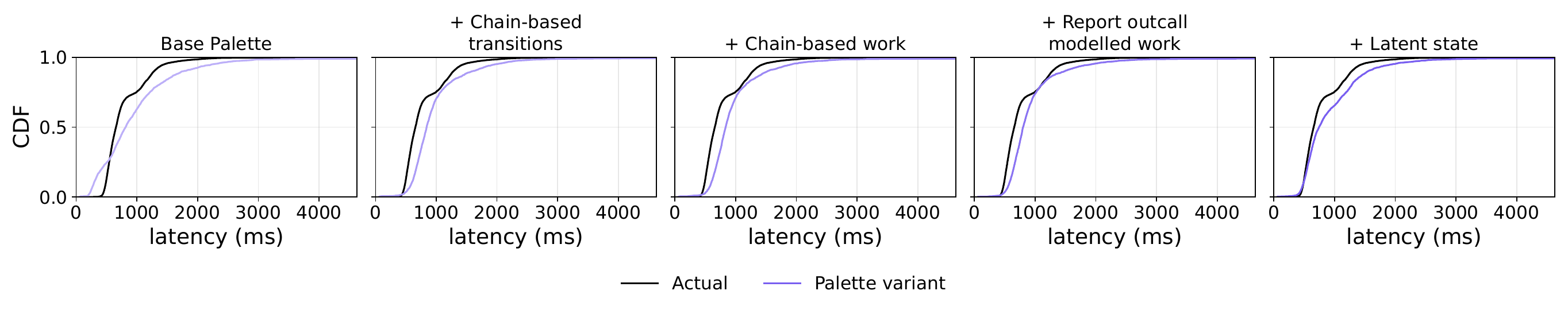}%
\caption{Modelling choices ablation for Uber cloning. Modeling dependencies within requests improves the latency fit.}%
\label{fig:uber_ablations_panel}%
\vspace{-3mm}%
\end{figure*}

\fi

\fakepara{Ablation Study.}
\autoref{fig:uber_ablations_panel} isolates the modeling choices that determine
the Uber clone's latency distribution. The base variant produces an overly
broad distribution: some requests complete too quickly, while much of the
distribution is shifted to higher latencies. Adding chain-based transitions
removes the unrealistically fast executions by conditioning control-flow
choices on request history. Chain-based work then conditions local work on the
same history, improving the shape through the middle of the distribution.
Modeling the work reported by outgoing calls further aligns the upper portion
of the generated and observed curves. Finally, request-level latent mode
captures correlated slowdowns caused by latent factors across an entire request rather than sampling
extra work independently at each service, leading to a more faithful
reproduction of the latency distribution.

\begin{table}[t]
\centering
\small
\begin{tabular}{lccc}
\toprule
\textbf{System} & \makecell{\textbf{Topology}\\\textbf{Learning (s)}} & \makecell{\textbf{CodeGen \&}\\\textbf{Build (s)}} & \textbf{Total (s)} \\
\midrule
Apollo & 14.8 & 45.8 & 60.6 \\
Hotel & 10.3 & 77.9 & 88.2\\
TrainTicket & 25.7 & 113.3 & 139.0\\
Uber (base) & 149.0 & 305.0 & 454.0 \\
Uber (full) & 3774.3 & 325.8 & 4100.1 \\
Alibaba & 252 (no gcm) & 31 (no build) & 283\\ 
\bottomrule
\end{tabular}
\caption{Time taken by \sys to generate each system.}
\label{tab:gen_time}
\end{table}

\fakepara{Generation Time.} \autoref{tab:gen_time} shows the time
taken by \sys to generate a fully deployed application
from a trace dataset.
\sys generates full systems in the order of minutes.
Even with all of \sys features enabled for Uber,
\sys can generate a representative system
in about an hour. %
\section{Related Work}%
\label{sec:related}

\fakepara{Open-source microservice benchmarks.}
Benchmark suites such as DeathStarBench~\cite{gan2019open},
TrainTicket~\cite{zhou2018poster}, and TeaStore~\cite{KiEiScBaGrKo2018-MASCOTS-TeaStore}
provide complete applications with meaningful service logic and have enabled
reproducible research across the systems community. However, these benchmarks
represent a small number of fixed application designs. Their scale, dependency
graphs, and request paths differ from those observed in large production
deployments~\cite{seshagiri2022sok,seemakhupt2023cloud}. \sys complements these applications by
generating configurable benchmarks from traces of large production systems. 
The resulting application does not recover the
original business logic, but it can reproduce a larger and more diverse request
topology without requiring access to the production system.

\fakepara{Configurable microservice generators.}
Synthetic generators trade application semantics for control over benchmark
structure. $\mu$Bench~\cite{detti2023mubench}, for example, generates
parameterized microservice applications from user-specified topologies and workloads. 
Creo~\cite{lubas2025creo} generates executable microservice applications
with configurable resource usage.
Other generators are tailored to a particular research objective:
MicroBricks~\cite{microbricks} preserves structural properties needed to
evaluate Hindsight~\cite{zhang2023benefit}, while Aletheia's application
generator~\cite{aletheiaappgen} creates workloads for studying cross-service
data-integrity violations~\cite{ferreira2026aletheia}, and
Sleuth~\cite{gan2024sleuth} generates microservices to rest root-cause analysis.
Mewbie~\cite{satish2025mewbie} uses distributed
traces to configure scale-adjustable microservice deployments, but relies on
predefined application skeletons. These systems are
useful when their configuration interface exposes the properties needed by an
experiment. \sys instead derives an explicit behavioral model from the input
traces: PFAs encode request paths and call ordering, while GCMs encode modeled
performance relationships. Researchers can modify the topology
to preserve the observed properties they require for their
intervention experiments.

\fakepara{Application cloning.}
Ditto~\cite{liang2023ditto} generates executable clones of cloud applications by reconstructing their service dependencies, per-service control and data flow, and low-level resource behavior.
While Ditto reconstructs the service dependency graph, 
it does not explicitly model the different execution paths that requests may follow or their associated probabilities.
In contrast, \sys infers a probabilistic model of request-level execution behavior, capturing alternative execution paths and their associated performance characteristics.
This model enables researchers to introduce targeted interventions while preserving 
user-specified properties through runtime control of the generated application.

\fakepara{Trace-driven modeling and simulation.}
Production trace studies characterize the structure and performance of large-scale microservice systems~\cite{luo2021characterizing,huye2023lifting,zhang2022crisp}, but do not generate executable replicas of the observed systems.
TraceUpscaler~\cite{sajal2024traceupscaler} transforms existing traces to study system behavior under higher loads.
DGG~\cite{du2024microservicegraphgenerator} uses production traces to generate workloads that retain structural properties of the original call graphs.
LatenSeer~\cite{zhang2023latenseer}, CausalSim~\cite{alomar2023causalsim}, Sage~\cite{gan2021sage} and the Mystery Machine~\cite{chow2014mysterymachine} 
use causal models for what-if analysis, while Agar~\cite{deshpande2026agar}  reasons about SLO compliance.
Slowpoke~\cite{xie2026slowpoke} performs controlled experiments on running applications to predict the throughput effects of hypothetical optimizations.
Unlike these approaches, \sys generates deployable microservice systems from production traces, enabling researchers to introduce and evaluate interventions on executable replicas without requiring access to the original applications.
\sys is complementary to techniques such as Slowpoke and Agar;
they could be applied to \sys-generated systems to evaluate their effectiveness across diverse, 
production-derived workloads and systems. %
\section{Discussion}
\label{sec:discussion}

\fakepara{Trace Dataset Coverage.} \sys generates a runnable system 
from distributed traces. Consequently, the efficacy of \sys is
dependent on the information contained in the input traces.
This is a useful information boundary—sanitized traces can share an executable facsimile
without disclosing proprietary code—but it also restricts which properties \sys
preserves and which interventions its output supports.
Moreover, trace datasets may not fully capture the original system.
An execution pathway that does not appear in the traces but
exists in the original system will not be captured by \sys
as part of its topology learning process.

\fakepara{Trace Completeness and Consistency.} The topology inferred by \sys is only as complete as the instrumentation.
Even a complete execution path may have insufficient
information to reconstruct the underlying system behavior.
For example, uninstrumented
actions, such as queueing, background processing, and
database operations, may only be observable through their
effects on span durations. Moreover, prior work has shown
that production trace datasets frequently contain incomplete 
or inconsistent traces due to data loss and context-propagation errors~\cite{huye2024systemizing}. 
Consequently, \sys can reproduce the observed characteristics of the original system, but
cannot guarantee the fidelity of behaviors or dependencies
that are missing in the input traces. %
\section{Conclusion}%
\label{sec:conclusion}

This paper presents \sys, a framework for generating representative and customizable microservice systems from distributed traces to support controlled intervention experiments.
\sys infers a system topology that captures the structural and performance characteristics of the original system, allows researchers to introduce targeted interventions while specifying properties to preserve, and generates deployable applications with an integrated runtime that maintains these properties during execution.
Our evaluation demonstrates that \sys can reproduce production-derived system characteristics and preserve selected properties under interventions.
By combining production representativeness with experimental flexibility, \sys enables researchers to evaluate systems techniques without requiring access to the original production systems.

 \if \ANON 0
\section*{Availability}

\sys is available for public use at \url{https://github.com/Blueprint-uServices/palette}

 \fi

\label{page:last}

\bibliographystyle{plain}
\bibliography{paper,bibdb/papers,bibdb/strings,bibdb/defs}

\end{document}